# The Hidden Role of Racah Parameters in Controlling the Thermal Response of $Mn^{4+}$ Luminescence

**A. Basheer[1], M. Szymczak[1], M. Piasecki[2], M. G. Brik[2-6], D. Szymanski[1], A. M. Srivastava[7], L. Marciniak[1]**

[1] Institute of Low Temperature and Structure Research, Polish Academy of Sciences, Okólna 2, 50-422 Wrocław, Poland

[2]Faculty of Science and Technology, Jan Długosz University, 42200 Częstochowa, Poland

[3]School of Integrated Circuits, Chongqing University of Posts and Telecommunications, Chongqing 400065, People’s Republic of China

[4]Centre of Excellence for Photoconversion, Vinča Institute of Nuclear Sciences - National Institute of the Republic of Serbia, University of Belgrade, Belgrade, Serbia

[5]Institute of Physics, University of Tartu, W. Ostwald Str. 1, Tartu 50411, Estonia

[6]Academy of Romanian Scientists, 050044 Bucharest, Romania

[7]Current Chemicals, Inc., 1099 Ivanhoe Road, Cleveland, OH 44110, USA

* corresponding author: l.marciniak@intibs.pl;

*KEYWORDS luminescence thermometry, $Mn^{4+}$ luminescence, lifetime-based luminescent thermometers, crystal structure engineering, thermometric performance optimization*

## Abstract

Although luminescence thermometry based on luminescence decay kinetics has attracted considerable scientific interest in recent years, the rational design of luminescent thermometers with predefined performance characteristics requires a comprehensive understanding of the relationship between crystal structure and thermometric properties. To address this challenge, the present study provides a systematic investigation of the thermometric performance of $NaLaMgTe_xW_{(1-x)}O_6:Mn^{4+}$ phosphors. The results demonstrate that the nephelauxetic parameter $\beta_1$, the $C/B$ ratio, and the energy of the $^2E$ excited state play a crucial role in determining both $S_{AMAX}$ and the average luminescence lifetime at low temperatures.

Since these quantities are directly related to the Racah parameters $B$ and $C$ (whose values are essentially host-dependent), the findings highlight the fundamental importance of these parameters in governing the spectroscopic and thermometric properties of $Mn^{4+}$-activated phosphors. These results provide valuable insights into the rational design and optimization of lifetime-based luminescent thermometers and emphasize the need to consider the individual contributions of the Racah parameters $B$ and $C$ when establishing structure–property relationships. This approach is particularly relevant for materials in which $Mn^{4+}$ ions occupy distorted octahedral coordination environments, where conventional crystal-field analyses based primarily on the $Dq/B$ ratio may not adequately capture the factors governing their thermometric performance.

## Introduction

An important advantage of remote temperature sensing over conventional contact thermometry is its ability to provide rapid, accurate, and remote temperature readout[1–6]. Among the various spectroscopic parameters employed in luminescence thermometry, two approaches offer particularly high application potential: those based on the luminescence intensity ratio and luminescence decay kinetics[6–8]. Although the vast majority of studies reported in the literature focus on ratiometric thermometry, an important advantage of lifetime-based temperature sensing is its relative insensitivity to light scattering and absorption by the surrounding medium, provided that these processes do not alter the intrinsic luminescence decay kinetics[8–10]. This characteristic is particularly beneficial for temperature measurements in optically challenging environments. Nevertheless, the rational design of luminescent thermometers with predefined sensing characteristics requires a comprehensive understanding of the mechanisms governing the temperature-dependent depopulation of excited states, together with the ability to control these processes.

Previous investigations on lifetime-based thermometry have predominantly focused on phosphors doped with lanthanide ions ($Ln^{3+}$), in which thermally activated multiphonon relaxation processes influence the luminescence decay kinetics[11–15]. However, owing to the effective shielding of the 4*f* electrons, the energies of the $Ln^{3+}$ electronic levels are relatively insensitive to changes in the host material[16]. Consequently, the possibilities for controlling thermally activated depopulation processes are largely restricted to modifying the phonon energies of the host lattice, with only limited control over the energy separation between the electronic states involved. This substantially constrains the extent to which the thermometric performance of such systems can be tailored through compositional engineering.

An alternative strategy involves co-doping lanthanide-based phosphors with additional $Ln^{3+}$ ions to activate phonon-assisted interionic energy transfer processes[17–20]. Although this approach introduces additional pathways for controlling the temperature dependence of luminescence decay kinetics, the achievable tunability of the sensing characteristics remains limited. In this context, phosphors doped with transition metal ions represent a particularly promising alternative to conventional $Ln^{3+}$-based luminescent thermometers[21–27]. Among them, $Mn^{4+}$-activated phosphors deserve special attention. Their luminescence is typically dominated by narrowband emission associated with the spin-forbidden $^2E \rightarrow {}^4A_2$ electronic transition[28–33]. Importantly, modifications of the host composition generally have a relatively limited influence on the energy of the $^2E$ level and, consequently, on the spectral position of the $Mn^{4+}$ emission band. In contrast, such modifications can substantially alter the energy of the $^4T_2$ excited state and, therefore, the probability of thermally activated nonradiative depopulation of the $Mn^{4+}$ emitting level. This unique combination provides an opportunity to significantly modify the thermometric performance of $Mn^{4+}$-based phosphors while maintaining a nearly unchanged emission wavelength.

From an application perspective, this is particularly advantageous because thermometers with substantially different sensing characteristics can be developed without requiring modifications to the optical detection configuration. Despite this important advantage, the development of $Mn^{4+}$-based luminescent thermometers has largely relied on empirical trial-and-error approaches rather than systematic, mechanism-driven material design. Therefore, comprehensive investigations aimed at identifying the key structural and electronic parameters governing their thermometric performance are urgently needed. Establishing quantitative structure-property relationships would provide a foundation for the rational development of luminescent thermometers with predefined operating temperature ranges, absolute relative sensitivities.

Based on the Tanabe-Sugano diagram for ions with a $3d^3$ electronic configuration, one might initially expect the thermal quenching rate of $Mn^{4+}$ luminescence to be governed predominantly by the crystal field strength experienced by the activator ions[34–36]. However, our previous investigations demonstrated that, within a selected group of $Mn^{4+}$ activated $(Sr/Ba)_2In(Ta/Nb)O_6$ double perovskite phosphors, the nephelauxetic effect, rather than the crystal field strength alone, plays a decisive role in determining the thermally activated depopulation of the $Mn^{4+}$ excited state[37]. Importantly, these findings revealed that controlling the nephelauxetic effect provides an effective strategy for tailoring both the absolute and relative sensitivities of $Mn^{4+}$-based luminescent thermometers. Nevertheless, establishing whether this relationship represents a general principle rather than a material-specific phenomenon requires extending the investigation to structurally and chemically distinct families of $Mn^{4+}$-activated phosphors. Such systematic studies are essential for developing a more universal model that quantitatively connects the local coordination environment, electronic structure, and thermal quenching processes with the resulting thermometric performance.

Therefore, in the present work, we investigate the $Mn^{4+}$-activated $NaLaMgTe_xW_{(1-x)}O_6$ (x = 0, 0.25, 0.5, 0.75, 1) phosphors to evaluate the validity the hypothesis that the nephelauxetic effect is a key parameter governing the thermometric performance of $Mn^{4+}$-based luminescence lifetime-based thermometers. This system was deliberately selected because $W^{6+}$ and $Te^{6+}$ possess markedly different electronic configurations, namely $5d^0$ and $4d^{10}$, respectively. Consequently, the $NaLaMgTe_xW_{(1-x)}O_6$ solid-solution series provides an ideal platform to systematically tune the local crystal field and covalency through $d^0$-$d^{10}$ cation substitution, while simultaneously introducing controlled *B*-site disorder. This unique combination enables a comprehensive investigation of how the nephelauxetic effect and structural disorder collectively influence the optical and thermometric properties of $Mn^{4+}$ luminescence.

By examining the relationship between the structural and electronic characteristics of the investigated phosphors and their temperature-dependent luminescence decay kinetics, we aim to determine whether the previously identified correlations can be extended to a broader class of materials. Ultimately, this approach is intended to advance the development of a predictive, mechanism-based framework for the rational design of luminescent thermometers with application-tailored sensing characteristics to simple and more complex host lattice such as those explored in the present work. Attention is given to the relationship between the $Mn^{4+}$-$O^{2-}$ bonding environment, $\beta_1$ nephelauxetic parameter the excited states ($^2E$ and $^4T_2$) energy separation the radiative average lifetimes $\tau_R$, and the thermometric parameters. The aim is to determine the extent to which these parameters govern the temperature dependency lifetime and thermometric performance and to assess whether any individual host dependent parameter can serve as a universal descriptor of the thermometric response in this series.

# Experimental

## *Synthesis*

$NaLaMgTe_xW_{(1-x)}O_6$:1%$Mn^{4+}$ (x = 0, 0.25, 0.5, 0.75, 1) phosphors were synthesized via a high temperature solid-state reaction route. Stochiometric amounts of sodium(I) carbonate $Na_2CO_3$, lanthanum(III) oxide $La_2O_3$ (99.99%), magnesium(II) oxide MgO (99.99%), tellurium(IV) oxide $TeO_2$ (99.999%), tungsten(VI) oxide $WO_3$ (99.998%), manganese(II) chloride tetrahydrate $MnCl_2.4H_2O$ (99%), were used as starting material to prepare the desired phosphors. The raw materials were thoroughly mixed and grounded in an agate mortar in hexane medium, followed by transfer into $Al_2O_3$ crucibles with covers and sintering at 1373 K for 12h in air with a heating rate of 10 K $min^{-1}$. After cooling to room temperature, the obtained products were reground into fine powders and used for subsequent structural and optical characterization.

## *Characterization*

The obtained materials were subsequently examined by X-ray powder diffraction (XRD) using a PANalytical X'Pert Pro diffractometer in Bragg-Brentano geometry equipped with an Anton Paar TCU1000 N temperature control unit using Ni-filtered Cu Kα radiation (V = 40 kV, I = 30 mA). Measurements were performed in the range of 10-90°, and the acquisition time was approximately 30 min. The morphology of the obtained powders was investigated by field-emission scanning electron microscope (FE-SEM) using an FEI Nova NanoSEM 230 equipped with an energy dispersive spectroscopy (EDS) spectrometer (EDAX Apollo X Silicon Drift Correction) with an energy resolution better than 135 eV. SEM images were acquired at an accelerating voltage of 5.0 kV in beam deceleration mode to improve surface resolution and minimize charging effects. EDS elemental mapping was performed at an accelerating voltage of 30.0 kV to investigate the distribution and homogeneity of the constituent elements in the investigated sample.

Excitation and emission spectrum were measured on a FLS1000 spectrometer from Edinburgh Instruments supplied with a 450 W xenon lamp as an excitation source, and the R928P side window photomultiplier tube from Hamamatsu as a detector. Time resolved photoluminescence measurements were performed to evaluate the excited state decay behavior of the $Mn^{4+}$ activated phosphors. The decay profiles were analyzed using a biexponential decay model, which considers two decay components associated with different relaxation processes:

$$I(t) = I_0 + A_1 \cdot \exp\left(-\frac{t}{\tau_1}\right) + A_2 \cdot \exp\left(-\frac{t}{\tau_2}\right) \tag{1}$$

where, $I(t)$ represent the emission intensity at time $t$, $I_0$ corresponds to the background signal, $A_1$ and $A_2$ are the pre-exponential factor and $\tau_1$ and $\tau_2$ denote the respective decay parameters. The average lifetime was calculated from the fitted decay parameters according to Eq (2):

$$\tau_{avr} = \frac{A_1 {\tau_1}^2 + A_2 {\tau_2}^2}{A_1 \tau_1 + A_2 \tau_2} \tag{2}$$

The temperature dependent measurements were carried out using a THMS600 heating cooling stage (Linkam) with stability and set-point resolution of 0.1 K.

## Results and discussion

The $NaLaMgTeO_6$ and $NaLaMgWO_6$ phosphors belong to the dual ordered double perovskite family with the general formula $AA'BB'O_6$. The $NaLaMgWO_6$ and $NaLaMgTeO_6$ compounds possesses monoclinic $C2/m$ (#12) and tetragonal ($P4/mmm$) space group symmetry, respectively[38–44]. These compounds crystallize in a distorted double perovskite framework, where $Na^+/La^{3+}$ and $Mg^{2+}/(Te^{6+}/W^{6+})$ cations occupy the $A/A'$ and $B/B'$ crystallographic sites, respectively[45]. The crystal structures of $NaLaMgTeO_6$ and $NaLaMgWO_6$, schematically illustrated in Figure 1a, exhibit a combination of layered ordering of the *A*/*A*’ site cations ($Na^+/La^{3+}$) and rock salt ordering of the *B/B’* site cations ($Mg^{2+}/Te^{6+}$ or $Mg^{2+}/W^{6+}$)[46,47] . The *B* and *B’* site cations are coordinated by six oxygen atoms, forming $MgO_6$ and $TeO_6/WO_6$ distorted octahedra, whereas $Na^+$ and $La^{3+}$ ions occupy the larger *A* and *A’* site polyhedral sites.

The crystal structure of $NaLaMgWO_6$ has been investigated in several studies. Knapp and Woodward assigned the compound to the monoclinic *C2/m* space group based on X-Ray powder diffraction analysis and described its structure in terms of layered $Na^+/La^{3+}$ ordering, rock salt ordering of $Mg^{2+}/W^{6+}$, and octahedral titling[48]. The reported tilt system was $a^0\bar{b}c^0$. Further structural complexity was subsequently reported by King et al, who combined selected area electron diffraction, neutron powder diffraction and high-resolution transmission electron microscopy to investigate a long period superstructure in $NaLaMgWO_6$. Their analysis attributed this superstructure to one-dimensional twinning of the octahedral tilts together with the compositional modulation involving the *A* site cations. The underlying tilt configuration was modelled as $\bar{a}\bar{a}c^0$, with tilt angles of approximately 8° about the a and b axes. In this present study *C2/m* was selected as the reference structural model for $NaLaMgWO_6$ because it provided a better match to the experimental X-ray diffraction pattern. The $WO_6$ octahedral geometry was therefore evaluated using this model, while the previously reported superstructure is acknowledged as additional structural.

Unlike the tungstate host, the tellurate structure contains a mirror plane symmetry element, which impose additional equivalence among oxygen positions, resulting in fewer distinct $Te^{6+}$-$O^{2-}$ bond lengths compared with the $WO_6$ octahedron. However, the number of inequivalent bond lengths alone does not fully describe the local octahedral distortion, angular deviation must also be considered. The average $W^{6+}$-$O^{2-}$ bond length in $NaLaMgWO_6$ is approximately 1.98 Å, whereas the average $Te^{6+}$-$O^{2-}$ bond length in $NaLaMgTeO_6$ is approximately 2.03 Å. In addition, the octahedral angular distortion is approximately 18º for $NaLaMgWO_6$ and approximately 26º for $NaLaMgTeO_6$. Thus, despite the presence of fewer inequivalent $Te^{6+}$-$O^{2-}$ bond lengths, $NaLaMgTeO_6$ exhibits larger angular distortion of the octahedral environment. The larger angular distortion in $NaLaMgTeO_6$ may indicates a lower local symmetry of the octahedral environment compared with $NaLaMgWO_6$. This demonstrates that the local structure distortion cannot be assessed solely from the bond lengths, as the O-*B*’-O bond angle also contribute to the local symmetry and crystal field environment. A greater angular distortion will also decrease the overlap between the $Mn^{4+}$ $3d$ wave functions and the $O^{2-}$ $2p$ wave functions, which would affect the degree of covalence of the Mn-O chemical bonds and the magnitude of the nephelauxetic effect.

One of the key structural differences between the two double perovskites lies in the ordering of the $Na^+$ and $La^{3+}$ cations on the *A*-site. In both compounds, the *B*-site cations exhibit complete (100%) ordering, which is not unexpected given the large charge difference ($\Delta q = 4$) between $Mg^{2+}$ and $Te^{6+}/W^{6+}$. In contrast, the degree of *A*-site ordering differs significantly between the two compounds. While the $W^{6+}$-containing perovskite exhibits complete (100%) *A*-site ordering, the $Te^{6+}$ analogue displays very limited ordering, with an ordering degree of less than 10%. The origin of this difference, which can be attributed to the different electronic configurations of $W^{6+}$ ($d^0$) and $Te^{6+}$ ($d^{10}$), is discussed in Ref.[48].

For the intermediate compositions with different $Te^{6+}$ and $W^{6+}$ ratio, the statistical distribution of $Te^{6+}$ and $W^{6+}$ ions over the *B’* site introduces compositional disorder and may disrupt the periodic superstructure observed in the pure tungstate phase, resulting in a non-uniform distribution of local octahedral environments with different crystal field strengths and bonding covalence. The transition in local octahedral environment from the $W^{6+}$ rich to $Te^{6+}$ rich compositions modifies the crystal filed environment surrounding $Mn^{4+}$ ions, which may contribute to the gradual evolution of the emission profile, as discussed in the following sections. Considering the similar octahedral coordination environment and comparable ionic radii of $Mn^{4+}$ (0.53 Å, CN = 6) and $Te^{6+}/W^{6+}$ (0.60 Å, CN = 6), $Mn^{4+}$ ions are expected to preferentially substitute the $Te^{6+}/W^{6+}$ sites in the host lattice[49,50] . The percentage difference in ionic radius between the substituted host cation and the dopant ion was calculated using:

$$D_R = \frac{R_m(CN) - R_d(CN)}{R_m(CN)} \times 100\% \tag{3}$$

where $R_m (CN)$ and $R_d (CN)$ are the ionic radii of the substituted host cation and dopant cation, respectively. The calculated $D_R$ value for $Mn^{4+}$ substitution at the $Te^{6+}/W^{6}$ sites is approximately 11.7% [51] . According to the reported literature, a radius mismatch below 30% is generally considered acceptable for dopant incorporation into inorganic host lattices[52] . Therefore, the obtained $D_R$ value supports the successful incorporation of $Mn^{4+}$ ions into the $NaLaMgTe_xW_{(1-x)}O_6$ lattice. The relatively small ionic radius difference between $Te^{6+}/W^{6+}$ (0.6 Å) and $Mn^{4+}$ (0.53 Å) facilitates the substitution process and confirms the suitability of $NaLaMgTe_xW_{(1-x)}WO_6$ as a host material[53]. Consequently, $Mn^{4+}$ ions experience a strong crystal field environment, resulting in the characteristics deep red emission associated with the spin forbidden $^2E \rightarrow {}^4A_2$ transition. However, the substantial charge mismatch between $Mn^{4+}$ and $W^{6+}/Te^{6+}$ ions is expected to promote the formation of structural defects associated with charge compensation. As demonstrated in previous studies of $NaLaMg(Te/W)O_6:Mn^{4+}$, $Mn^{4+}$ ions can simultaneously substitute for $Te^{6+}$ and $Mg^{2+}$ ions, whose coordination polyhedra share a common oxygen ion. This substitution mechanism can be expressed as follows[45]:

$$2Mn^{4+} \rightarrow Te^{6+}/W^{6+} + Mg^{2+} \tag{4}$$

Such a coupled substitution mechanism ensures complete charge compensation, as the total positive charge of two $Mn^{4+}$ ions is equal to the combined charges of one $Te^{6+}/W^{6+}$ ion and one $Mg^{2+}$ ion. Consequently, the incorporation of $Mn^{4+}$ through this mechanism can preserve local charge neutrality without requiring additional charge-compensating defects.

The phase purity and crystal structure of the synthesized $NaLaMgTe_xW_{(1-x)}O_6$:1%$Mn^{4+}$ (x = 0, 0.25, 0.5, 0.75, 1) phosphors prepared by the solid-state reaction method were investigated by powder X-Ray diffraction (XRD). As shown in Figure 1b, all diffraction peaks of the prepared samples are in good agreement with the standard ICSD patterns of $NaLaMgTeO_6$ (ICSD 174388) and $NaLaMgWO_6$ (ICSD 174386), confirming the formation of monoclinic double perovskites. No additional diffraction peaks corresponding to secondary phases or impurities were observed, indicating the high phase purity of the synthesized phosphors. Furthermore, the low concentration of $Mn^{4+}$ ions does not produce any detectable change in the crystal structure, indicating that $Mn^{4+}$ ions are successfully incorporated into the host lattice without altering the monoclinic double perovskite framework.

Further insight into the evolution of the local structural environment of $Mn^{4+}$ with increasing $Te^{6+}$ concentration was obtained from Rietveld refinement of the XRD patterns (Figure 1c). The results indicate that the progressive incorporation of $Te^{6+}$ ions does not significantly affect the unit cell volume ($V$) (Figure 1d), which remains nearly constant at approximately 242.3 $Å^3$ throughout the investigated compositional series. Nevertheless, the structural analysis reveals that changes in the distribution and ordering of $W^{6+}$ and $Te^{6+}$ ions are accompanied by the development of lattice microstrain in $W^{6+}$-containing compounds. A certain degree of microstrain is already observed for $NaLaMgWO_6$, and its magnitude progressively increases with increasing $Te^{6+}$ concentration, reaching a maximum value of 0.20% for x = 0.75 (Figure 1e). As discussed above, the presence of $W^{6+}$ ions also influences the geometry of the *B*-site coordination polyhedra, leading to deviations from ideal octahedral symmetry. To quantitatively evaluate these structural changes, the tetragonal distortion parameter was calculated according to the formalism proposed by Howard et al[54] .

The obtained results reveal a systematic, monotonic increase in the tetragonal distortion parameter with decreasing $Te^{6+}$ concentration across the entire investigated compositional series (Figure 1f). This observation indicates that $Te^{6+}$ incorporation decreases local distortions of the *B*-site coordination environment, despite the negligible changes in the overall unit cell volume. It is important to emphasize that $W^{6+}$ ions possess an empty $5d$ electron shell ($d^0$ configuration), which makes them susceptible to second-order Jahn-Teller distortions[48] . This effect can induce an off-center displacement of $W^{6+}$ ions within their coordination octahedra, resulting in deviations from ideal octahedral symmetry. Consequently, the $W^{6+}$ rich compositions are expected to enhance the overall degree of structural distortion within the investigated series of materials. Importantly, the distinct compositional dependences of microstrain and tetragonal distortion suggest that these parameters reflect different aspects of structural modification, namely lattice-level strain and local deviations from octahedral symmetry, respectively. To gain deeper insight into the structural characteristics of $NaLaMgTe_xW_{(1-x)}O_6:1\%Mn^{4+}$ (x = 0, 0.25, 0.5, 0.75, 1), room-temperature Raman spectroscopy measurements were performed (Figure 1g). The Raman spectra of all investigated compositions exhibit considerable similarities, consistent with their monoclinic crystal structures[55,56] . Four main groups of Raman-active modes can be distinguished, centered at approximately 150, 300, and 450 $cm^{-1}$, as well as in the high-wavenumber region between 750 and 900 $cm^{-1}$. The low-wavenumber bands (100-300 $cm^{-1}$) are predominantly associated with lattice vibrations involving the *A*-site cations and their interactions with the surrounding oxygen atoms, including Na-O vibrations. The Raman modes located around 450 $cm^{-1}$ can be attributed to bending and deformation vibrations of the oxygen octahedra. In contrast, the high-wavenumber region is dominated by octahedral stretching vibrations, with bands in the ranges of 750-850 and 850-900 $cm^{-1}$ associated with symmetric and asymmetric stretching modes, respectively. Interestingly, the most pronounced spectral differences accompanying the progressive substitution of $Te^{6+}$ by $W^{6+}$ ($W^{6+}$ rich) are observed in the high-wavenumber region, particularly in the relative intensities of the bands located at 750-850 and 850-900 $cm^{-1}$. These changes suggest that the $Te^{6+}/W^{6+}$ substitution primarily affects the local bonding environment and vibrational characteristics of the $TeO_6$ and $WO_6$ octahedra, rather than inducing substantial modifications of the overall crystal structure. The evolution of the relative band intensities may reflect differences in the metal-oxygen bond characteristics and local octahedral distortions associated with the replacement of $Te^{6+}$ by $W^{6+}$, while the preservation of the main Raman features indicates that the fundamental structural framework remains largely unchanged across the investigated stoichiometry.

The Raman bands also broaden as $W^{6+}$ is progressively replaced by $Te^{6+}$. This broadening arises not only from the random distribution of $W^{6+}$ and $Te^{6+}$ on the *B*-site but also from the increasing degree of Na/La disorder on the *A*-site with increasing $Te^{6+}$ content. Consistent with this interpretation, the Raman spectrum of pure $NaLaMgTeO_6$ is significantly broader than that of $NaLaMgWO_6$.

SEM images revealed the formation of submicrometer- and micrometer-sized particles in all three investigated samples $NaLaMgTeO_6:Mn^{4+}$, $NaLaMgTe_{0.5}W_{0.5}O_6:Mn^{4+}$, and $NaLaMgWO_6:Mn^{4+}$ (Figures 1h-j). The particles exhibit irregular morphologies with a tendency to form larger agglomerates. Some crystallites display well-defined facets and edges, suggesting the formation of relatively well-developed crystalline particles. Notably, the progressive substitution of $W^{6+}$ by $Te^{6+}$ does not induce substantial changes in the overall particle morphology, although minor differences in particle size and shape can be observed. Furthermore, EDS elemental mapping confirmed a relatively homogeneous spatial distribution of the constituent elements within the investigated particles. The corresponding Mn elemental maps are presented in Figures 1h-j, while EDS maps of the remaining elements are provided in the Supporting Information (Figures S1-S3).

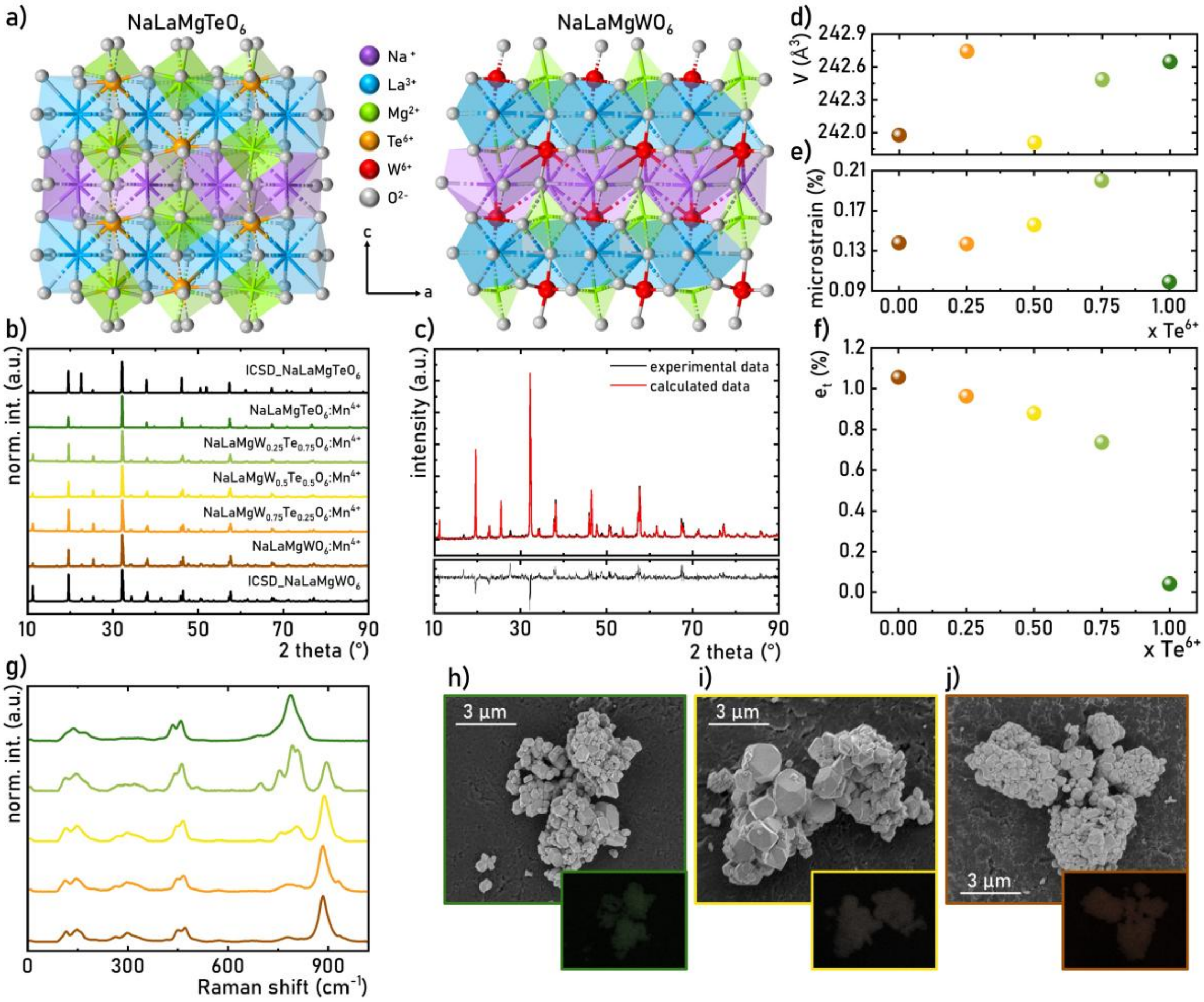

**Figure 1.** Schematic representations of the crystal structures of the double perovskites $NaLaMgTeO_6$ and $NaLaMgWO_6$ -a). XRD patterns of $NaLaMgTe_xW_{(1-x)}O_6:Mn^{4+}$ (x = 0, 0.25, 0.5, 0.75, 1) compared with the reference patterns of $NaLaMgTeO_6$ (ICSD 174388) and $NaLaMgWO_6$ (ICSD No. 174386) -b); representative results of Rietveld refinement of the XRD pattern of $NaLaMgTeO_6:Mn^{4+}$ -c) the influence of the $Te^{6+}$ ions concentration of the $V$ of the unit cell – d) microstrains – e) and tetragonal distortion of the $BO_6$ octahedra – f); room-temperature Raman spectra of $NaLaMgTe_xW_{(1-x)}O_6:Mn^{4+}$ (x = 0, 0.25, 0.5, 0.75, 1) -g); SEM images of $NaLaMgTeO_6:Mn^{4+}$ -h), $NaLaMgTe_{0,5}W_{0,5}O_6:Mn^{4+}$ -i), and $NaLaMgWO_6:Mn^{4+}$ -j), together with the corresponding EDS elemental maps of Mn.

The luminescence properties of $Mn^{4+}$ ions can be interpreted using the configurational coordinate diagram and the Tanabe-Sugano diagram for ions with a $3d^3$ electronic configuration (Figure 2a)[35,57–63]. Owing to the high effective positive charge of $Mn^{4+}$ ions, they typically experience a strong crystal field, resulting in the $^2E$ state being the lowest excited state. Consequently, the luminescence spectra of $Mn^{4+}$-doped phosphors are generally dominated by the emission band associated with the $^2E \rightarrow {}^4A_2$ electronic transition, largely irrespective of the host material composition. Upon optical excitation, electrons are promoted from the $^4A_2$ ground state to the higher-energy $^4T_1$ or $^4T_2$ excited states, followed by rapid nonradiative relaxation to the $^2E$ state[35,37,61,64,65]. Subsequent radiative depopulation of this state gives rise to a spectrally narrow emission band, typically located around 700 nm. According to the Tanabe-Sugano diagram, the energy of the $^2E$ state is almost insensitive to the crystal field strength and is influenced primarily by changes in interelectronic repulsion within $3d^3$ electron configuration associated with the nephelauxetic effect[66]. In contrast, the energy of the $^4T_2$ state exhibits a pronounced dependence on crystal field strength and, consequently, on the composition and local coordination environment of the host material. This distinction is particularly important from the perspective of thermal quenching, as the relative energies and configurational coordinate potentials of the $^2E$ and $^4T_2$ states influence the activation barrier for thermally induced nonradiative depopulation of the emitting state. Within the configurational coordinate model, thermal activation can enable population transfer from the $^2E$ state toward the $^4T_2$ potential energy surface, followed by nonradiative relaxation to the $^4A_2$ ground state. Therefore, modifications of the $^4T_2$ state energy and the Stokes shift associated with the $^4A_2 \leftrightarrow {}^4T_2$ transition can significantly influence the thermal stability of $Mn^{4+}$ luminescence and, consequently, the thermometric performance of $Mn^{4+}$-based phosphors.

The excitation spectra of $NaLaMgWO_6:Mn^{4+}$ and $NaLaMgTeO_6:Mn^{4+}$ monitored at the $Mn^{4+}$ emission wavelength exhibit two broad bands assigned to the spin-allowed but parity-forbidden $^4A_2 \rightarrow {}^4T_1$ and $^4A_2 \rightarrow {}^4T_2$ electronic transitions, with the maxima around 28,498 $cm^{-1}$ and 19,847 $cm^{-1}$ for $NaLaMgWO_6:Mn^{4+}$and 27,670 $cm^{-1}$ and 19,580 $cm^{-1}$ for $NaLaMgTeO_6:Mn^{4+}$ (Figure 2b), respectively. It is worth emphasizing that the observed excitation bands exhibit considerably larger full widths at half maximum than those typically reported for $Mn^{4+}$-doped phosphors[62,63]. As discussed above, $Mn^{4+}$ ions may occupy both $Mg^{2+}$ and $Te^{6+}/W^{6+}$ crystallographic sites in the investigated structures. Consequently, the potential coexistence of $Mn^{4+}$ ions in distinct coordination environments should be considered when interpreting the excitation spectra of these materials. Deconvolution of the excitation spectra recorded at 93 K reveals noticeable differences in the energies of the individual electronic transitions of $Mn^{4+}$ ions across the investigated samples with different compositions (Figure 2b). These variations may reflect changes in the local crystal field strength and interelectronic interactions arising from the different coordination environments of $Mn^{4+}$ ions and the composition-dependent structural modifications of the host lattice (Table 1). In addition to these intense excitation bands, a relatively weak feature located at approximately 23,908 $cm^{-1}$ is observed and assigned to the spin-forbidden ${}^4A_2 \rightarrow {}^2T_2$ transition. Owing to its spin-forbidden character, this transition exhibits considerably lower intensity than the ${}^4A_2 \rightarrow {}^4T_1$ and ${}^4A_2 \rightarrow {}^4T_2$ electronic transitions. At higher excitation energies, additional contributions associated with host lattice absorption (HL) and $O^{2-} \rightarrow Mn^{4+}$ ligand-to-metal charge transfer (CT) are also observed.

Comparison of the emission spectra recorded at 93 K reveals that all investigated $NaLaMgTe_xW_{(1-x)}O_6:Mn^{4+}$ phosphors exhibit characteristic $Mn^{4+}$ luminescence centered around 700 nm (Figure 2c). Nevertheless, noticeable differences in the spectral profiles are observed depending on the $Te^{6+}/W^{6+}$ composition. In particular, progressive broadening of the $Mn^{4+}$ emission band is observed with increasing $Te^{6+}$ concentration. Among the end-member compositions, $NaLaMgWO_6:Mn^{4+}$ exhibits a relatively narrow emission band with distinguishable spectral splitting, whereas $NaLaMgTeO_6:Mn^{4+}$ displays a considerably broader emission profile. The broader emission of $Mn^{4+}$ in $NaLaMgTeO_6$ is attributed to the considerable disorder between the $Na^+/La^{3+}$ cations on the *A*-site of the double perovskite.

The spectral positions of the $Mn^{4+}$ excitation bands provide information about the crystal field strength experienced by the activator ions. In particular, the crystal field splitting parameter, $Dq$, can be estimated from the energy of the ${}^4A_2 \rightarrow {}^4T_2$ transition using the relationship:

$$Dq = \frac{E({}^4A_2 \rightarrow {}^4T_2)}{10} \tag{5}$$

where $E({}^4A_2 \rightarrow {}^4T_2)$ represents the energy of the corresponding electronic transition. Analysis of the excitation spectra recorded at 93 K reveals that the energy of the ${}^4A_2 \rightarrow {}^4T_2$ transition varies from 20,147 to 20,450 $cm^{-1}$ depending on the $Te^{6+}/W^{6+}$ composition, demonstrating that compositional modifications influence the local crystal field strength of $Mn^{4+}$ ions. Comparison of the end-member compositions indicates that $NaLaMgTeO_6{:}Mn^{4+}$ exhibits a lower ${}^4A_2 \rightarrow {}^4T_2$ transition energy (20,277 $cm^{-1}$) than $NaLaMgWO_6{:}Mn^{4+}$ (20,450 $cm^{-1}$), corresponding to a blueshift of the excitation band upon substitution of $W^{6+}$ with $Te^{6+}$. This difference can be rationalized by considering the structural characteristics of the corresponding octahedral environments. In particular, the shorter metal-oxygen bond length reported for $NaLaMgWO_6$ (1.94 Å), compared with $NaLaMgTeO_6$ (2.03 Å), is consistent with a stronger crystal field interaction ($Dq/B = 2.26$) in the tungstate-based host. According to the approximate relationship between crystal field strength and metal-ligand distance, $Dq \sim R^{-5}$, a reduction in the metal-oxygen distance is expected to increase the crystal field splitting[57,62,67]. Accordingly, the larger $Dq$ value obtained for $NaLaMgWO_6{:}Mn^{4+}$ is consistent with its shorter metal-oxygen bond length. Nevertheless, local octahedral distortions, differences in metal-oxygen bonding, and the distribution of $Mn^{4+}$ ions among available crystallographic sites may also contribute to the observed changes in crystal field strength. Overall, the evolution of the excitation and emission spectra demonstrates that substitution of $W^{6+}$ with $Te^{6+}$ provides an effective means of modifying the local electronic environment of $Mn^{4+}$ ions while preserving their characteristic narrowband red luminescence. Importantly, the observed changes in the $^4A_2 \rightarrow {}^4T_2$ transition energy indicate that compositional engineering can influence the energetic position of the $^4T_2$ state, which is expected to affect the thermally activated nonradiative depopulation of the $^2E$ emitting state. These observations provide an experimental basis for further investigating the relationship between host composition, crystal field strength, the nephelauxetic effect, and the thermometric performance of the investigated phosphors.

To further understand the relationship between the local structure and $Mn^{4+}$ luminescence behavior, the Racah parameter $B$ and $C$ and nephelauxetic parameter $\beta_1$ were calculated using equations given below and the obtained values are summarized in Table 1.

$$B = \frac{\left(\frac{\Delta E_T}{Dq}\right)^2 - 10\left(\frac{\Delta E_T}{Dq}\right)}{15\left(\frac{\Delta E_T}{D_q} - 8\right)} Dq \tag{6}$$

$$\Delta E_T = E({}^4T_{1g}) - E({}^4T_{2g}) \tag{7}$$

$$C = 0.328\Delta E_E - 2.59B + 0.59\frac{B^2}{Dq} \tag{8}$$

$$\Delta E_E = E({}^2E_g) \tag{9}$$

The nephelauxetic $\beta_1$ parameter was calculated using the following equation[36]:

$$\beta_1 = \sqrt{\left(\frac{B}{B_0}\right)^2 + \left(\frac{C}{C_0}\right)^2} \tag{10}$$

where $B_0$ and $C_0$ represent the Racah parameters for $Mn^{4+}$ ion in free state ($B_0 = 1160$ $cm^{-1}$, $C_0 = 4303$ $cm^{-1}$)

**Table 1**. The Racah parameters and spectroscopic parameters of $Mn^{4+}$ ions in the analyzed host materials.

| **host** | ***B*** | ***Dq/B*** | ***C*** | ***C/B*** | $\boldsymbol{\beta_1}$ | $\mathbf{^2E}$ | $\mathbf{^4T_2}$ |
| --- | --- | --- | --- | --- | --- | --- | --- |

| | **($cm^{-1}$)** | | **($cm^{-1}$)** | | | **($cm^{-1}$)** | **($cm^{-1}$)** |
|---|---|---|---|---|---|---|---|
| $NaLaMgWO_6$ | 903.55 | 2.26 | 2629 | 2.91 | 0.99 | 14409 | 20450 |
| $NaLaMgW_{0.75}Te_{0.25}O_6$ | 912.36 | 2.23 | 2605 | 2.85 | 0.994 | 14394 | 20363 |
| $NaLaMgW_{0.5}Te_{0.5}O_6$ | 915.02 | 2.21 | 2601 | 2.84 | 0.995 | 14394 | 20243 |
| $NaLaMgW_{0.25}Te_{0.75}O_6$ | 922.05 | 2.18 | 2582 | 2.79 | 0.997 | 14373 | 20147 |
| $NaLaMgTeO_6$ | 899.12 | 2.25 | 2654 | 2.95 | 0.991 | 14456 | 20277 |

The obtained results reveal a nonmonotonic dependence of the $Dq/B$ ratio on the $W^{6+}$ concentration. Specifically, $Dq/B$ initially decreases from 2.26 for $NaLaMgWO_6$:$Mn^{4+}$ to 2.18 for the $NaLaMgW_{0.25}Te_{0.75}O_6$ composition, followed by an increase to 2.25 for the $NaLaMgTeO_6$-based compound (Figure 2d). The Racah parameters, $B$ increases with $Te^{6+}$ ions concentration monotonically up to $NaLaMgW_{0.25}Te_{0.75}O_6$:$Mn^{4+}$ and drops down for $NaLaMgTeO_6$:$Mn^{4+}$ (Figure 2e). Reversed situation is observed in the case of $C$, which decreases slightly with $Te^{6+}$ ions concentration and again increases for $NaLaMgTeO_6$:$Mn^{4+}$ (Figure 2f). Consequently, the nephelauxetic parameter, $\beta_1$, increases from 0.99 for $NaLaMgWO_6$:$Mn^{4+}$ to 0.997 for $NaLaMgW_{0.25}Te_{0.75}O_6$: $Mn^{4+}$ and drops again to 0.991 for $NaLaMgTeO_6$:$Mn^{4+}$ (Figure 2g).

Within the solid-solution series, excluding the $NaLaMgTeO_6$ end member, increasing $Te^{6+}$ concentration results in (1) an increase in $B$, (2) a decrease in $C$, and (3) an increase in $\beta_1$. Although the magnitude of these variations is relatively small (for instance, $\beta_1$ increases by only 0.6%), the slight increases in $B$ and $\beta_1$ suggest a progressive increase in the ionic character of the bonding environment around the $Mn^{4+}$ ion with increasing $Te^{6+}$ content. This observation indicates that the $(Mg/W)O_6$ perovskite framework exhibits greater covalent character than the corresponding $(Mg/Te)O_6$ framework. The difference can be attributed to variations in cation–anion orbital hybridization. Specifically, $W^{6+}$ possesses empty $5d$ orbitals that can effectively hybridize with $O^{2-}$ $2p$ orbitals, promoting significant $W^{6+}$ $5d$-O $2p$ covalent interactions. In contrast, the filled $Te^{6+}$ $4d^{10}$ orbitals limits the extent of orbital hybridization, resulting in weaker $Te^{6+}$-$O^{2-}$ covalent interactions and, consequently, a more ionic bonding character in the $(Mg/Te)O_6$ framework. A similar situation takes place in $Y_2Ti_2O_7$ and $Y_2Sn_2O_7$ pyrochlores, where empty $3d$ shell of $Ti^{4+}$ increases covalency in the Ti-O bods, whereas filled $4d$ shell of $Sn^{4+}$ does not offer any space to share O $2p$ electron density[68]. Nonetheless, the energy of the $^2E$ level hardly changes with increasing $Te^{6+}$ content. For example, the $^2E$ level for x=0 and x=0.75 are located at 14,409 $cm^{-1}$ (694 nm) and 14,373 $cm^{-1}$ (695 nm), respectively. This shows that within these compositions, the bonding is driven by the $(Mg/Te)O_6$ framework.

The differences between the optical properties of the $Mn^{4+}$ ion in the two end members, $NaLaMgWO_6$ and $NaLaMgTeO_6$ were compared. The $O^{2-} \rightarrow Mn^{4+}$ CT band is at lower energy in the tungstate double perovskite due to the more covalent framework that is driven by the orbital hybridization differences and by the shorter average metal oxygen bond length (1.94 Å) in $NaLaMgWO_6:Mn^{4+}$ compared with $NaLaMgTeO_6:Mn^{4+}$ (2.03 Å). Therefore, the $^2E$ is located at lower energy in the tungstate perovskite (14,409 $cm^{-1}$). Also, larger angular distortion of the $MnO_6$ octahedron in $NaLaMgTeO_6:Mn^{4+}$ may further reduce the $Mn^{4+}$-$O^{2-}$ covalent bonding and contribute to its higher $Mn^{4+}$ emission energy compared with $NaLaMgWO_6:Mn^{4+}$.

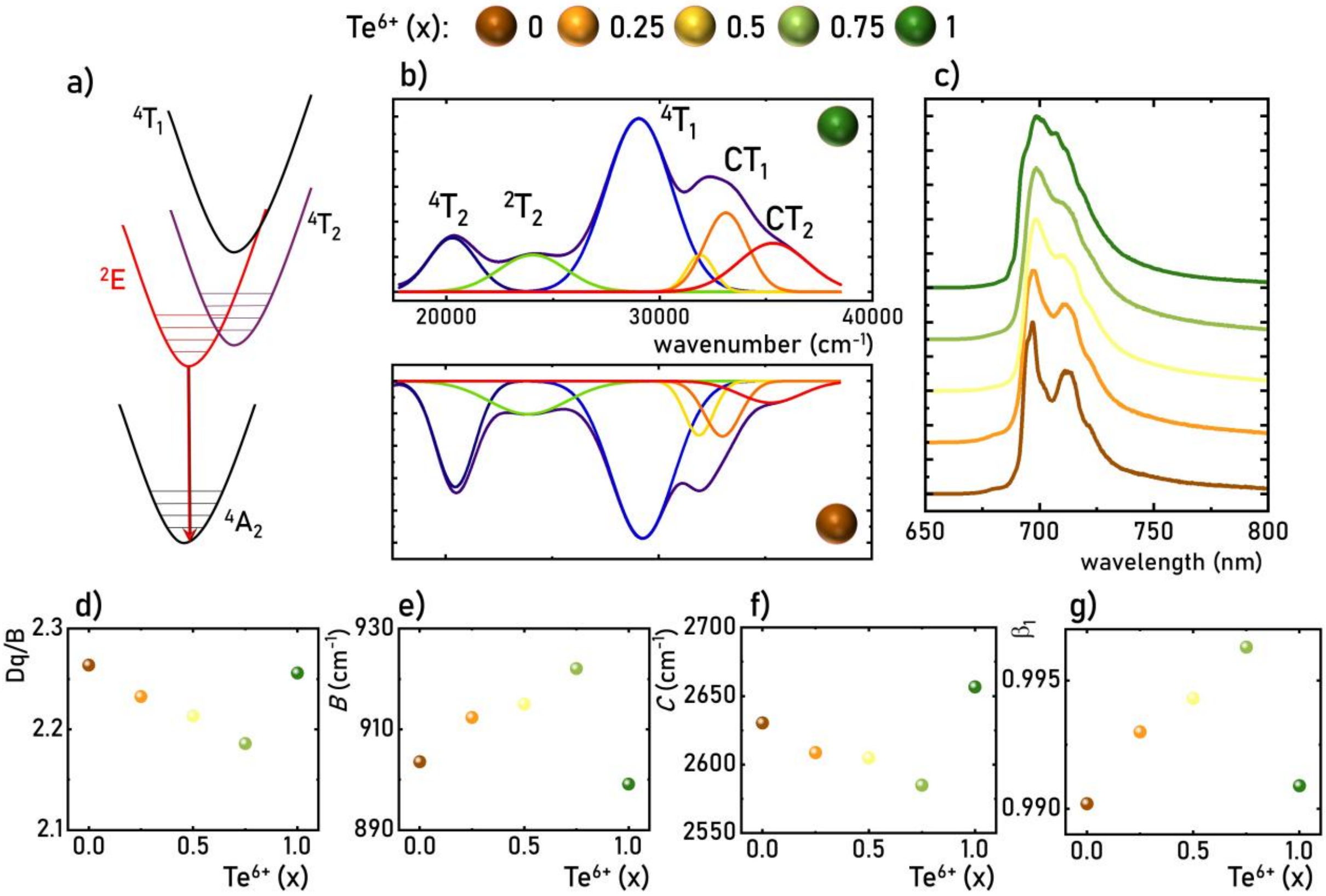

**Figure 2**. Simplified configurational coordination diagram of $Mn^{4+}$ ions - a) deconvolution of excitation spectra of $NaLaMgTeO_6:Mn^{4+}$ and $NaLaMgWO_6:Mn^{4+}$ measured at 93 K - b); comparison of normalized emission spectra of all analyzed compounds measured at 93 K - c) the influence of $Te^{6+}$ ions concentration on the $Dq/B$ - d), $B$ - e), $C$ - f) and $\beta_1$ - g).

To investigate the influence of temperature on the spectroscopic properties of the studied phosphors, their emission spectra were recorded over the temperature range of 93 - 573 K (Figure 3a and S4-7). In all investigated compositions, a progressive decrease in the $Mn^{4+}$ luminescence intensity was observed with increasing temperature (Figure 3b). This behavior can be attributed to thermally activated nonradiative depopulation of the $^2E$ excited state, associated with the population of the $^4T_2$ state and subsequent relaxation to the $^4A_2$ ground state ($^2E \rightarrow {}^4T_2 \rightarrow {}^4A_2$ processes). Within the configurational coordinate model discussed above, this process is governed by the activation barrier associated with the intersection of the relevant excited-state potential energy surfaces. Analysis of the temperature-dependent integrated $Mn^{4+}$ emission intensity reveals a noticeable influence of the host material composition on the thermal stability of luminescence. At relatively low temperatures, the emission intensity remains nearly unchanged, whereas pronounced thermal quenching becomes evident above approximately 200 K. The most rapid decrease in luminescence intensity is observed for the $Te^{6+}$-based composition, while increasing the $W^{6+}$ content generally improves the thermal stability of $Mn^{4+}$ emission (Figure 3b). To quantitatively characterize these differences, the $T_{50}$ parameter was determined as the temperature at which the integrated luminescence intensity decreases to 50% of its initial low-temperature value. Depending on the host composition, $T_{50}$ varies from 410 K for $NaLaMgTeO_6:Mn^{4+}$ to 440 K for $NaLaMgW_{0.75}Te_{0.25}O_6:Mn^{4+}$ (Figure 3c).

It is instructive to examine the relationship between the experimental $T_{50}$ values of the solid-solution members and the energy of the $Mn^{4+}$ $^4T_2$ excited state. Previous studies have generally established that an increase in the energy of the $^4T_2$ level (increasing $Dq/B$) leads to higher thermal-quenching temperatures, as the energy gap between the emitting $^2E$ state and the thermally activated $^4T_2$ state becomes larger[69]. However, the behavior observed in the $NaLaMgTe_xW_{(1-x)}O_6$ samples appears to contradict this trend. Incorporation of $Te^{6+}$ lowers the energy of the $^4T_2$ level, consistent with the longer $Mn^{4+}$-$O^{2-}$ bond distances and the resulting weaker crystal field strength, yet the thermal-quenching temperature increases. This apparent discrepancy suggests that factors beyond the absolute energy of the $^4T_2$ level are influencing the thermal stability of the $Mn^{4+}$ emission. In particular, the results imply that the Stokes shift associated with the $^4T_2 \rightarrow {}^4A_2$ transition is not constant across the series, but instead decreases with increasing $Te^{6+}$ content. Consequently, as the perovskite framework becomes more ionic and structurally rigid, the degree of excited-state lattice relaxation is reduced, leading to a smaller Stokes shift. This reduction partially offsets the lowering of the $^4T_2$ energy and increases the activation barrier for nonradiative relaxation, thereby enhancing the thermal-quenching temperature. The observed increase in $T_{50}$ with $Te^{6+}$ substitution therefore suggests that variations in electron-phonon coupling and lattice relaxation play a more significant role than the $^4T_2$ energy alone in determining the thermal stability of $Mn^{4+}$ luminescence in this material system (Figure 3d).

Extending this reasoning to the end-member $NaLaMgTeO_6$ would predict a substantially higher $T_{50}$, which is clearly inconsistent with the experimental observations. In fact, the pure tellurate exhibits the lowest $T_{50}$ value in the series, only 410 K. A plausible explanation is that the significant Na/La disorder on the *A*-site reduces lattice rigidity, thereby facilitating larger local structural relaxation in the $^4T_2$ excited state and increasing the Stokes shift. The distortion in the $^4T_2$ state is of their Jahn-Teller type[69]. This situation is analogous to the low quantum efficiency of the $Cr^{3+}$ $^4T_2 \rightarrow {}^4A_2$ emission in glasses, where the inherently disordered nature of the glass network leads to larger Stokes shifts, and consequently greater nonradiative losses[70].

Alternatively, in strong-field sites, the higher is the $C/B$ ratio the lower is the energy separation between the $^2E$ and $^4T_2$ states and thus lower thermal stability of $Mn^{4+}$ luminescence is expected. Therefore, in the $NaLaMgTe_xW_{(1-x)}O_6:Mn^{4+}$ phosphor the change in the $T_{50}$ can be considered as a composition induced modification of $C/B$ ratio. Importantly, the observed correlation provides further evidence that the thermally activated depopulation of the $Mn^{4+}$ emitting state can be systematically controlled through modifications of the local electronic environment, offering a potential route toward the rational design of luminescent thermometers with tailored operating temperature ranges.

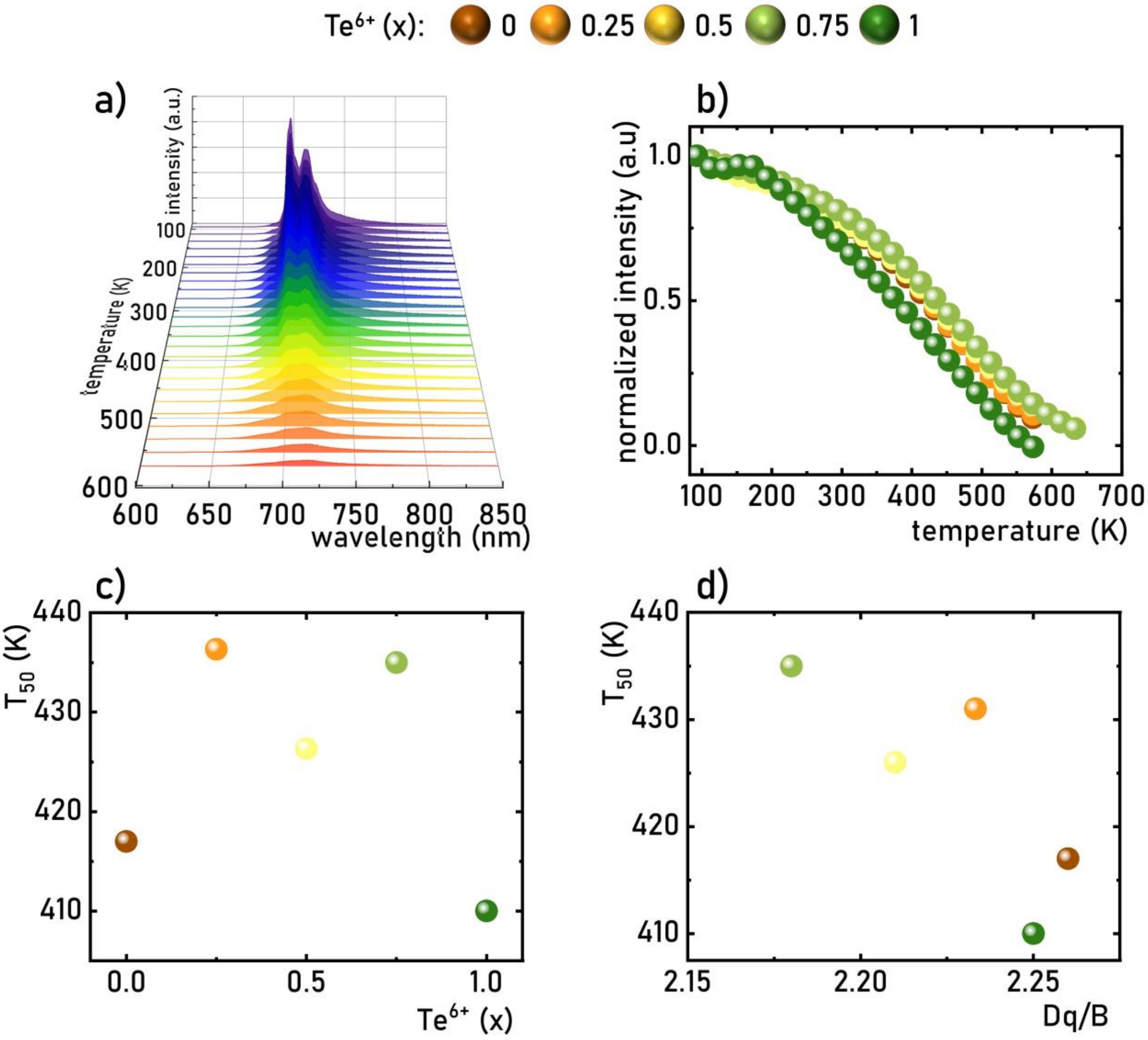

**Figure 3**. Thermal dependence of emission spectra of $NaLaMgTeO_6:Mn^{4+}$ - a); thermal dependence of integral emission intensity of $Mn^{4+}$ ions in $NaLaMgTe_xW_{(1-x)}O_6:Mn^{4+}$ - b); $T_{50}$ as a function of $Te^{6+}$ concentration - c) and *Dq/B* - d)

In addition to the reduction in luminescence intensity, thermally activated depopulation of the $^2E$ excited state of $Mn^{4+}$ ions is expected to result in a shortening of its excited-state lifetime. To verify this hypothesis, temperature-dependent luminescence decay curves were recorded for all investigated phosphors over the temperature range of 93-573 K (Figure 4a S8-11). As illustrated for the representative $NaLaMgTeO_6:Mn^{4+}$ sample, increasing temperature leads to a progressive acceleration of the luminescence decay kinetics, accompanied by a more pronounced deviation from single-exponential behavior. Importantly, none of the investigated samples exhibits perfectly single-exponential decay kinetics, even at 93 K. This feature may be associated with local structural disorder or to $Mn^{4+}$ occupying both the $Mg^{2+}$ and $W^{6+}/Te^{6+}$ sites simultaneously, which generates a distribution of $Mn^{4+}$ coordination environments and may facilitate additional nonradiative depopulation pathways of the $^2E$ excited state. To quantitatively evaluate the influence of temperature on the luminescence decay kinetics, the average lifetime ($\tau_{avr}$) was determined according to the procedure described in Note S1 of Supporting Information. The obtained results reveal a monotonic decrease in $\tau_{avr}$ with increasing temperature for all investigated compositions, confirming the progressive activation of nonradiative relaxation processes (Figure 4b). At 93 K, the $\tau_{avr}$ range from 1.79 ms for $NaLaMgTeO_6{:}Mn^{4+}$ to 1.35 ms for $NaLaMgWO_6{:}Mn^{4+}$ (Figure 4c). Within the solid-solution series, $\tau_{avr}$ increases from 1.35 ms for x=0 to about 1.5 ms for x=0.25 beyond which it decreases monotonically. Decreasing of the radiative lifetime or increasing radiative decay rate indicates an increase in the magnitude of odd parity distortion. These distortions maybe attributed to the random distribution of the $W^{6+}/Te^{6+}$ ions on the *B*-site of the perovskite. The radiative lifetime also depends on the $^2E$-$^4T_2$ energy separation, and this aspect will be discussed subsequently.

The temperature dependence of $\tau_{avr}$ was subsequently analyzed to determine the activation energy ($\Delta$), representing the energy difference between the minimum of the $^2E$ excited-state potential energy surface and the intersection point of the $^2E$ and $^4T_2$ configurational coordinate potentials, according to the following equation:

$$\tau_E = \frac{\tau_{stat}\left(1+\exp\left(\frac{-h\omega}{kT}\right)+3\exp\left(\frac{-\Delta}{kT}\right)\right)}{\left(1+\frac{\tau_{stat}}{\tau_{dyn}}\exp\left(\frac{-h\omega}{kT}\right)\right)\left(\left(\frac{V_S-O}{\Delta^t}\right)^2+3\exp\left(\frac{-\Delta}{kT}\right)\right)} \tag{11}$$

where, $\tau_{stat}$, $\tau_{dyn}$, $h\omega$, $\Delta$, $\Delta_t$, $V_{S-O}$ and $k$ represent radiative transition kinetic parameter generated by static odd parity crystal field and probability of radiative transition generated by odd parity crystal vibration, phonon mode of the host materials, real energy difference between $^2E$ and $^4T_2$ states, and the energy difference determined from excitation spectrum, spin-orbital coupling constant and Boltzmann constant, respectively.

Similarly to the low-temperature lifetime, the obtained activation energies do not exhibit a clear dependence on $W^{6+}$ concentration (Figure 4d). Within the solid-solution series, $\Delta$ varies from approximately 780 $cm^{-1}$ to 900 $cm^{-1}$, indicating the presence of a distribution of activation barriers for the nonradiative relaxation process in $NaLaMgTe_xW_{(1-x)}O_6$:$Mn^{4+}$. This distribution can be attributed again to the random occupation of the *B*-site by $Te^{6+}$ and $W^{6+}$ cations, together with the $Na^+$/$La^{3+}$ disorder on the *A*-site at higher values of $x$. As a result, $Mn^{4+}$ ions experience a range of local crystal-field environments, leading to variations in the energy barriers governing nonradiative decay.

The monotonic shortening of $\tau_{avr}$ with increasing temperature indicates that luminescence decay kinetics can serve as a reliable thermometric parameter. Therefore, the absolute thermal sensitivity ($S_A$) was determined according to the following relationship:

$$S_A = \frac{\Delta \tau}{\Delta T} \tag{12}$$

The temperature dependence of $S_A$ exhibits a similar profile for all investigated compositions (Figure 4e). Initially, $S_A$ increases with increasing temperature, reaches a maximum value ($S_{A\mathrm{MAX}}$), and subsequently decreases upon further heating. Nevertheless, both the magnitude of $S_{A\mathrm{MAX}}$ and the temperature at which it occurs ($T@S_{AMAX}$) depend on the host material composition, demonstrating that compositional modifications influence not only the thermal stability of $Mn^{4+}$ luminescence but also its thermometric performance. In particular, $S_{A\mathrm{max}}$ generally decreases with increasing $Te^{6+}$ concentration, from 2.87 $\mu s\ K^{-1}$ for $NaLaMgWO_6:Mn^{4+}$ to 2.23 $\mu s\ K^{-1}$ for $NaLaMgW_{0.25}Te_{0.75}O_6:Mn^{4+}$, although a deviation from this trend is observed for the $NaLaMgTeO_6:Mn^{4+}$ composition (Figure 4f). In contrast, no clear systematic dependence of $T@S_{A\text{max}}$ on $W^{6+}$ concentration can be established (Figure 4g). Nevertheless, these findings demonstrate that modifications of the $Te^{6+}/W^{6+}$ ratio influence the thermally activated depopulation of the $Mn^{4+}$ emitting state and, consequently, the performance of lifetime-based luminescent thermometers. Importantly, the absence of a simple monotonic relationship between $W^{6+}$ concentration and the investigated spectroscopic and thermometric parameters suggests that their evolution cannot be explained solely by nominal composition. Instead, the combined effects of local structural disorder, crystal field strength, and interelectronic repulsion should be considered when establishing structure-property relationships for the rational design of $Mn^{4+}$-based luminescent thermometers.

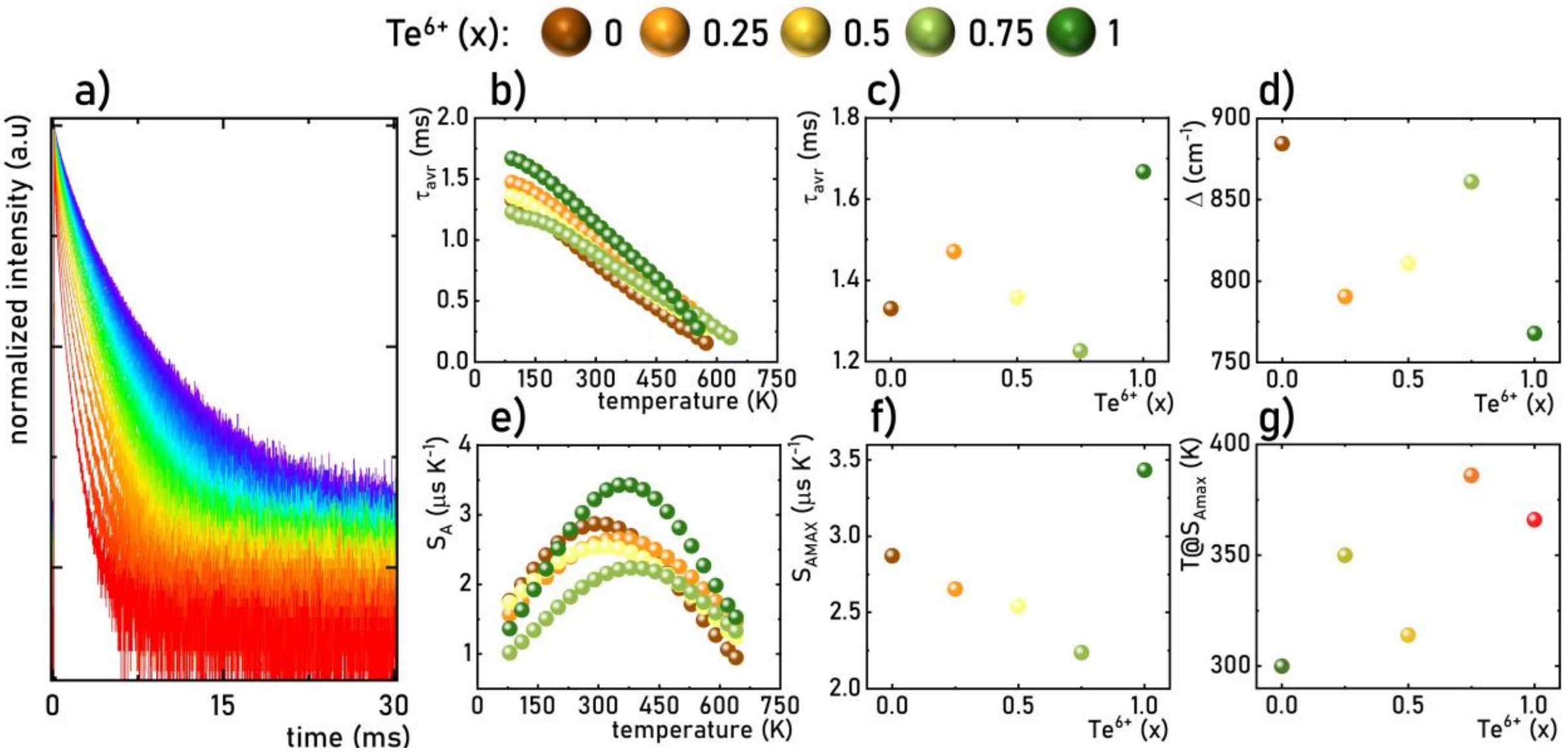

**Figure 4**. Thermal evolution of luminescence decay profiles of $NaLaMgTeO_6:Mn^{4+}$ - a); thermal dependence of $\tau_{avr}$ for $NaLaMgTe_xW_{(1-x)}O_6:Mn^{4+}$ - b); the influence of $Te^{6+}$ concentration of the $\tau_{avr}$ measured at 93 K - c) and on $\Delta$ -d); thermal evolution of $S_A$ - e) and $S_{AMAX}$ - f) and $T@S_{AMAX}$ - g) as a function of $Te^{6+}$ concentration.

One of the key parameters used to evaluate the performance of luminescence thermometers is the relative thermal sensitivity ($S_R$), which can be expressed as follows:

$$S_R = \frac{1}{\tau} \frac{\Delta \tau}{\Delta T} \times 100\% = \frac{1}{\tau} S_A \tag{13}$$

For thermometers based on luminescence decay kinetics, the relative sensitivity can be expressed as the product of two fundamental parameters: the average lifetime ($\tau_{avr}$) and the absolute thermal sensitivity ($S_A$). Both quantities play essential roles in determining the overall thermometric performance, although they reflect different aspects of the temperature-dependent luminescence response. Therefore, to gain a deeper understanding of the factors governing the sensitivity of the investigated materials, their individual contributions will first be analyzed separately. In the case of $Mn^{4+}$ ions, the crystal field strength is expected to play a particularly important role in determining the $\tau_{avr}$. This relationship originates from the influence of the crystal field on the energy of the $^4T_2$ excited state and, consequently, on the degree of mixing between the wavefunctions of the $^2E$ and $^4T_2$ states induced by the spin-orbit interaction. As the energy separation between these states decreases, the contribution of the spin-allowed $^4T_2$ character to the predominantly spin-forbidden $^2E \rightarrow {}^4A_2$ transition increases, potentially enhancing its radiative transition probability and shortening the lifetime of the $^2E$ excited state. Accordingly, for $Mn^{4+}$ ions occupying nearly ideal octahedral coordination sites, an increase in crystal field strength is generally expected to increase the energy separation between the $^2E$ and $^4T_2$ states and, consequently, prolong the $\tau$. This interpretation is consistent with the experimental results obtained for the $NaLaMgTe_xW_{(1-x)}O_6:Mn^{4+}$ phosphors (Figure 5a). Indeed, a clear relationship is observed between the $Dq/B$ ratio and the average lifetime of the $^2E$ state determined at 93 K**,** with higher $Dq/B$ values generally corresponding to longer lifetimes. The only exception is the $W^{6+}$-containing end member, which deviates from this trend. This behavior may be associated with the previously discussed distortion of the coordination octahedra occupied by $Mn^{4+}$ ions, which can modify the electronic structure and transition probabilities beyond the effects described by the conventional crystal field model. In addition, low symmetry component of crystal field splits the orbital triplet $^4T_2$, and its lowest split sublevel moves down thus reducing the energy gap to the $^2E$ state.

In our previous investigations of the $(Sr/Ba)_2In(Ta/Nb)O_6{:}Mn^{4+}$ family of compounds, a monotonic dependence of $\tau_{avr}$ on the nephelauxetic parameter $\beta_1$ was identified[37]. Therefore, the possibility of a similar relationship was also examined for the $NaLaMgTe_xW_{(1-x)}O_6{:}Mn^{4+}$ phosphors. Interestingly, the present results reveal an opposite tendency: excluding the $W^{6+}$-containing end member, $\tau_{avr,93K}$ decreases with increasing $\beta_1$, in contrast to the behavior previously reported for the $(Sr/Ba)_2In(Ta/Nb)O_6{:}Mn^{4+}$ compounds (Figure 5b). However, this apparent correlation should be interpreted with particular caution. Within the investigated series, $\beta_1$ varies by only approximately 0.1%, whereas the corresponding change in $\tau_{avr}$ reaches approximately 30%. It suggests that the main factor that determines the values of the $\beta_1$ parameter is very weakly correlated with the parameters (such as odd parity distortions and crystal field strength) that determine $\tau_{avr}$. Consequently, the nephelauxetic effect cannot be reliably identified as the dominant factor controlling the $\tau_{avr}$ in this particular system. To further clarify the structural factors affecting the excited-state dynamics of $Mn^{4+}$ ions, the relationship between $\tau_{avr,93K}$ and the tetragonal distortion parameter was also investigated (Figure 5c). However, no significant correlation was identified, suggesting that this particular descriptor of local octahedral deformation does not independently account for the observed differences in luminescence kinetics. In contrast, a nearly linear correlation was found between the magnitude of lattice microstrain and $\tau_{avr,93K}$ (Figure 5d). This observation is particularly interesting because it suggests that structural modifications associated with the incorporation of $W^{6+}$ ions may influence the electronic structure of $Mn^{4+}$ centers, potentially affecting both radiative and nonradiative processes. Nevertheless, microstrain represents an averaged measure of structural disorder and cannot directly quantify the local coordination geometry of $Mn^{4+}$ ions. Therefore, establishing a causal relationship between microstrain and excited-state dynamics would require more detailed structural and spectroscopic investigations, preferably involving single-crystal samples. Such studies, although scientifically valuable, extend beyond the scope of the present work.

As discussed above, the energy separation between the $^2E$ and $^4T_2$ excited states is also expected to influence the luminescence decay kinetics. Surprisingly, however, no unambiguous correlation between these parameters is observed for the $NaLaMgTe_xW_{(1-x)}O_6:Mn^{4+}$ phosphors (Figure 5e). This discrepancy may originate from several factors. First, the experimentally determined average lifetime reflects the combined contributions of radiative and nonradiative depopulation processes, whereas the intrinsic radiative lifetime would provide a more direct measure of the influence of electronic-state mixing on the radiative transition probability. As demonstrated by the temperature-dependent measurements, the lifetime of the $^2E$ state decreases continuously throughout the investigated temperature range, without reaching a well-defined low-temperature plateau. This observation suggests that the lifetime measured at 93 K may not accurately represent the intrinsic radiative lifetime. Measurements extending to substantially lower temperatures, preferably around 10 K, could therefore provide more reliable information by further suppressing thermally activated nonradiative processes. For example, the lifetime of $Mn^{4+}$ in NaLaMgTeO6 at 12 K was measured to be 2.45 ms-2.61 ms, depending on the excitation wavelength used[45]. Second, the activation energy $\Delta$ was determined indirectly by fitting the temperature dependence of the luminescence decay kinetics. Consequently, its value depends on the assumptions underlying the applied thermal quenching model and may be affected by the coexistence of different $Mn^{4+}$ local environments or competing excited-state depopulation pathways. These factors can complicate the interpretation of the relationship between the experimentally determined activation energy and the electronic structure of the emitting centers.

Importantly, an additional relationship emerges from the analysis of the investigated materials: the average lifetime of the $^2E$ excited state increases with increasing energy of the $^2E$ level (Figure 5f). This observation indicates that the absolute energy of the emitting state may constitute an additional descriptor of the luminescence kinetics in the investigated compounds. Although the microscopic origin of this dependence requires further clarification, the observed trend highlights the complex interplay between crystal field interactions, local structural distortions, and excited-state dynamics in determining the spectroscopic properties of $Mn^{4+}$-activated phosphors.

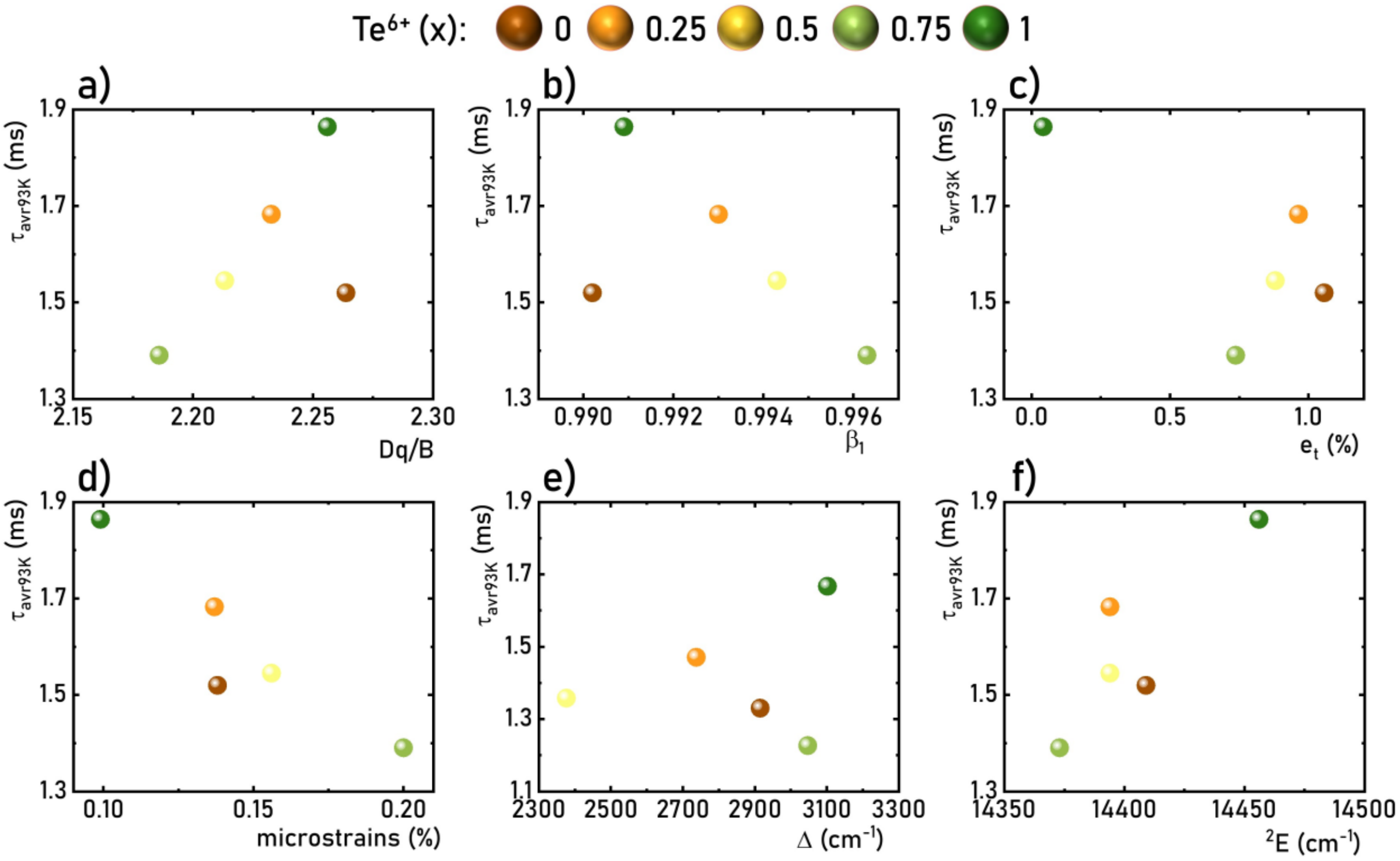

**Figure 5**. The influence of *Dq/B* - a), $\beta_1$ - b) $e_t$ - c), microstrains - d), $\Delta$ - e) and energy of the $^2E$ state - f) on the $\tau_{avr}$ measured at 93 K for the $NaLaMgTe_xW_{(1-x)}O_6:Mn^{4+}$.

The absolute thermal sensitivity also exhibits several noteworthy correlations with the spectroscopic parameters of $Mn^{4+}$ ions in the investigated series of materials. In particular, the maximum absolute sensitivity ($S_{AMAX}$) increases almost linearly with increasing $Dq/B$ ratio, with the exception of $NaLaMgTeO_6:Mn^{4+}$ (Figure 6a), while an opposite trend is observed for the nephelauxetic parameter $\beta_1$ (Figure 6b). Considering that $S_{AMAX}$ reflects the maximum rate of temperature-induced shortening of the lifetime of the $^2E$ excited state, an increase in $Dq/B$ might initially be expected to reduce $S_{AMAX}$ by increasing the energy separation between the $^2E$ and $^4T_2$ states and consequently suppressing thermally activated nonradiative depopulation. However, such an interpretation implicitly assumes that the $C/B$ ratio remains constant. Since $C/B$ significantly influences the relative energies of the excited states of $Mn^{4+}$ ions, its contribution to the thermometric response must also be considered. As discussed above, an increase in $C/B$ reduces the energy separation between the $^2E$ and $^4T_2$ excited states of $Mn^{4+}$ ions. Consequently, a higher $C/B$ ratio may facilitate thermally activated nonradiative depopulation of the $^2E$ state, potentially enhancing the temperature dependence of the luminescence decay kinetics and increasing $S_{AMAX}$. Interestingly, the analysis performed for the $NaLaMgTe_xW_{(1-x)}O_6:Mn^{4+}$ series reveals an almost linear increase in $S_{AMAX}$ with increasing $C/B$, supporting the proposed relationship between interelectronic interactions, excited-state energetics, and thermometric performance. These findings suggest that the influence of crystal field strength on thermal sensitivity cannot be interpreted independently of changes in the Racah parameters, particularly their ratio $C/B$.

To further investigate the role of structural modifications, the relationships between $S_{AMAX}$ and the tetragonal distortion parameter (Figure 6c), as well as lattice microstrain, were examined (Figure 6d). Similarly to the behavior previously observed for $\tau_{avr}$, no significant correlation was identified between $S_{AMAX}$ and tetragonal distortion. In contrast, $S_{AMAX}$ systematically decreases with increasing microstrain. One possible explanation is that structural distortions associated with lattice microstrain modify the local coordination environment of $Mn^{4+}$ ions and, consequently, the relative energies and coupling of the $^2E$ and $^4T_2$ excited states.

However, the precise influence of these modifications on the thermal depopulation pathways remains uncertain, and the observed correlation alone does not establish a direct causal relationship. An additional relationship was identified between $S_{AMAX}$ and the activation energy $\Delta$ determined from the temperature-dependent luminescence decay kinetics. With the exception of the sample containing $NaLaMgW_{0.25}Te_{0.75}O_6:Mn^{4+}$, $S_{AMAX}$ increases with increasing $\Delta$ (Figure 6e). Although this trend may initially appear counterintuitive, since a higher activation energy would generally be expected to suppress thermally activated nonradiative processes at a given temperature, it should be emphasized that $S_{AMAX}$ represents the maximum absolute sensitivity achieved over the investigated temperature range rather than the sensitivity at a fixed temperature. Consequently, changes in the activation energy may shift the temperature interval over which the most pronounced shortening of the lifetime occurs, thereby influencing the magnitude of $S_{AMAX}$. A quantitative interpretation of this relationship therefore requires simultaneous consideration of the activation energy, intrinsic excited-state lifetime, and temperature dependence of the nonradiative depopulation rate. Most importantly, a monotonic increase in $S_{AMAX}$ is observed with increasing energy of the $^2E$ excited state across the investigated compositional series (Figure 6f). This finding is particularly intriguing, as it suggests that the absolute energy of the emitting state may represent an additional spectroscopic descriptor associated with the thermometric performance of $Mn^{4+}$-activated phosphors. Although the physical origin of this relationship remains to be established, it highlights the importance of considering not only the crystal field strength and nephelauxetic effect but also the absolute positions of the excited electronic states when developing structure-property relationships for luminescence thermometry. Further systematic investigations are warranted to determine whether this correlation is specific to the present material family or represents a more general trend that could be exploited in the rational design of highly sensitive lifetime-based luminescence thermometers.

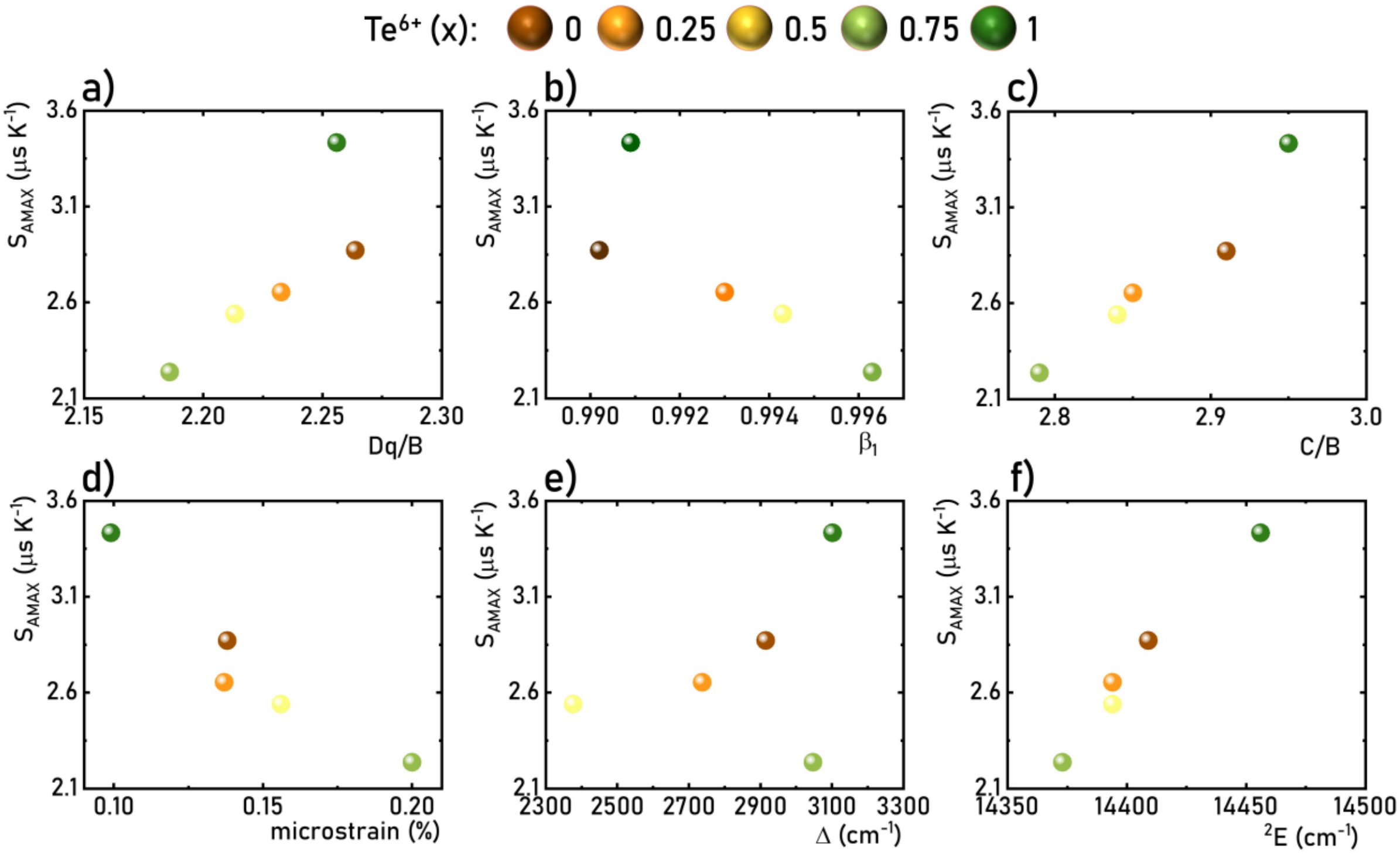

**Figure 6**. The influence of $Dq/B$ - a), $\beta_1$ - b), $C/B$ - c), microstrains - d), $\Delta$ - e) and energy of the $^2E$ state - f) on the $S_{AMAX}$ for the $NaLaMgTe_xW_{(1-x)}O_6:Mn^{4+}$.

In summary, considering the observed correlations between $\beta_1$, $C/B$, and the energy of the $^2E$ level with $S_{AMAX}$ and $\tau_{avr}$ at 93 K, it can be concluded that the Racah parameters $B$ and $C$ play a crucial, yet frequently overlooked, role in determining the spectroscopic and thermometric properties of luminescent materials. Conventionally, such analyses are primarily limited to the $Dq/B$ ratio, which, particularly in materials containing distorted octahedral coordination environments, may lead to incomplete or potentially misleading interpretations. Therefore, future investigations aimed at establishing reliable structure-property relationships in luminescence thermometry should explicitly consider variations in both Racah parameters $B$ and $C$, rather than relying exclusively on the conventional $Dq/B$ approach.

# Conclusions

In this work, a systematic investigation of the influence of $Te^{6+}$ content in $NaLaMgTe_xW_{(1-x)}O_6:Mn^{4+}$ on the spectroscopic properties of $Mn^{4+}$ ions was performed. To establish how modifications of the host material composition affect the thermometric performance of lifetime-based luminescence thermometers, the temperature-dependent spectroscopic properties of the investigated materials were comprehensively analyzed. The results indicate that $Mn^{4+}$ ions occupy both the $W^{6+}/Te^{6+}$ and $Mg^{2+}$ crystallographic sites, although the dominant luminescence originates from $Mn^{4+}$ ions located at the $W^{6+}/Te^{6+}$ sites. Interestingly, variations in the host material composition do not significantly affect the spectral position of the emission band associated with the $^2E \rightarrow {}^4A_2$ electronic transition. In contrast, pronounced changes are observed in the energies of the $^4T_2$ and $^4T_1$ excited states, demonstrating that compositional modifications influence the electronic structure of $Mn^{4+}$ ions despite the relatively stable energy of the emitting $^2E$ state.

The spectroscopic analysis revealed that the nephelauxetic parameter $\beta_1$ varies by only approximately 0.1% across the investigated compositional series, whereas considerably more pronounced variations are observed in the $Dq/B$ ratio. Analysis of the temperature-dependent luminescence decay kinetics demonstrated that both the lifetime at 93 K ($\tau_{93K}$) and the absolute thermal sensitivity ($S_A$) exhibit systematic trends with $Dq/B$. However, the extremely narrow variation of $\beta_1$ prevents reliable conclusions regarding its influence on the thermometric properties of the investigated materials. Importantly, a positive correlation was identified between the average luminescence lifetime ($\tau_{avr}$) and the energy of the $^2E$ excited state, suggesting that the absolute energy of the emitting level may represent an additional parameter relevant to the optimization of lifetime-based luminescence thermometers. The maximum absolute thermal sensitivity ($S_{AMAX}$) was found to increase with increasing $Dq/B$, although a substantially stronger correlation was established with the $C/B$ ratio. This observation can be rationalized by considering the influence of the Racah parameters on the electronic energy-level structure of $Mn^{4+}$ ions. In particular, variations in the $B$ and $C$ parameters modify the relative positions of the excited states described by the Tanabe-Sugano diagram, thereby affecting the energy separation between the $^2E$ and $^4T_2$ levels. An increase in $C/B$ reduces this energy separation, potentially facilitating thermally activated depopulation of the $^2E$ state through the $^4T_2$ level and consequently enhancing the temperature dependence of the luminescence decay kinetics. The experimentally observed increase in $S_{AMAX}$ with increasing $C/B$ is therefore consistent with the proposed relationship between interelectronic interactions, excited-state energetics, and thermometric performance. Furthermore, $S_{AMAX}$ was also found to increase monotonically with the energy of the $^2E$ excited state, highlighting another intriguing relationship between the electronic structure of $Mn^{4+}$ ions and their thermometric response. Considering that the Racah parameters $B$ and $C$ collectively determine the energy of the $^2E$ excited state, the $C/B$ ratio, and the magnitude of the nephelauxetic effect, the present results indicate that the optimization of interelectronic repulsion parameters may offer a more effective strategy for controlling the thermometric performance of $Mn^{4+}$-activated phosphors than relying exclusively on the conventionally employed $Dq/B$ ratio. In particular, the strong correlation between $C/B$ and $S_{AMAX}$ suggests that the simultaneous consideration of both Racah parameters could provide a more comprehensive framework for establishing structure–property relationships and guiding the rational design of lifetime-based luminescence thermometers with tailored thermometric characteristics. These findings emphasize that crystal field strength alone is insufficient to fully describe the thermal response of $Mn^{4+}$ luminescence and identify the electronic interactions represented by the Racah parameters as important factors in the development of advanced luminescence thermometric materials.

**Acknowledgements:**

This work was supported by the National Science Center (NCN) Poland under project no. DEC-2023/49/B/ST5/03384.